\documentclass[reprint,aps, prl, footinbib, superscriptaddress,amsmath,amssymb,floatfix,nobibnotes]{revtex4-2}
\usepackage{graphicx}% Include figure files
\usepackage{dcolumn}% Align table columns on decimal point
\usepackage{bm}% bold math
\usepackage{hyperref}
\usepackage{cleveref}
\usepackage{color}

\newcommand{\matnot}[1]{{\bm{\mathrm{#1}}}}

\newcommand{\vecnot}[1]{\bm{#1}}
\newcommand{\hatnot}[1]{\bm{\hat{#1}}}

\begin{document}

\preprint{APS/123-QED}

\title{Critical transition to oscillations in disordered self-aligning active solids}% 

%\title{Acto-elastic waves in self-aligning active solids}
%\title{Spontaneous oscillations in living solids arising from active self-alignment}

\author{Sander C. Kammeraat}
\affiliation{Instituut-Lorentz for Theoretical Physics, Universiteit Leiden, 2333 CC Leiden, Netherlands}

\author{Silke Henkes}%
 \email{shenkes@lorentz.leidenuniv.nl}
\affiliation{Instituut-Lorentz for Theoretical Physics, Universiteit Leiden, 2333 CC Leiden, Netherlands}

\date{\today}% It is always \today, today,

\begin{abstract}
Soft active solids, such as dense human crowds or confined epithelial cell sheets can exhibit spontaneous oscillations, emerging from an interplay between elasticity and motility, in the form of a coupling torque known as self-alignment. Despite its generality, a unified theoretical framework of these self-aligning solids, enabling quantitative predictions of the dynamics, has so far been lacking. Here we derive an exact nonlinear displacement equation for the constituents of the solid incorporating both elasticity and noise, precisely the regime of realistic living systems. Linearisation using the normal modes of the solid maps the dynamics onto damped, driven oscillations, with a transition to global, system-size oscillations as a function of alignment strength and noise. Our theoretical predictions for the dynamics, including velocity and polarization spectra are an excellent match to  simulations of dense, disordered packings. At the continuum level, the linearized theory shows that the onset of oscillations is a critical phase transition and predicts the emergence of traveling acto-elastic waves. 
\end{abstract}

\maketitle

%\tableofcontents

%\section{Introduction}
Active solids range from living materials such as cell sheets, biofilms and even dense human crowds, to active colloidal or granular assemblies.
%, such as biofilms \cite{xu2023autonomous}, epithelial cell sheets \cite{peyretSustainedOscillationsEpithelial2019,petrolli2019confinement} and dense human crowds \cite{gu2025emergence} 
Coupling between activity and elastic interactions in such soft active solids induces spatiotemporal correlations akin to active `turbulence' \cite{mandal2020extreme,henkesDenseActiveMatter2020,keta2024emerging}. More strikingly, it also leads to spontaneous collective oscillations \cite{xu2023autonomous,peyretSustainedOscillationsEpithelial2019,petrolli2019confinement,gu2025emergence}, actuation \cite{baconnier2022selective} and exotic forms of elasticity \cite{sknepnek2023generating,tan2022odd,fruchart2023odd}. This rich phenomenology has inspired the design of artificial active solids to explore different forms of feedback, resulting in new collective behavior \cite{saintyves2024self,dauchot2026active} and functional materials \cite{veenstra2025adaptive}. 
%A theoretical understanding of how the local microscopic interplay between elasticity and activity shapes the collective behavior of these solids is therefore crucial to both understand biology and to advance material engineering. 

The specific coupling of \emph{self-alignment}, in which the motility of a particle aligns with the total (elastic) force, is ubiquitous in active systems \cite{baconnier2025self}. It is at the root of the emergent oscillations in biofilms \cite{xu2023autonomous}, robotic networks \cite{baconnier2022selective}, cell sheets \cite{peyretSustainedOscillationsEpithelial2019,petrolli2019confinement} and human crowds \cite{gu2025emergence}, yet theoretical understanding remains limited.
Early work \cite{henkes2011active} highlighted the role of oscillations along low-energy elastic modes, and in the case of a noiseless self-aligning crystal, stability analysis proved helpful in capturing the transition to oscillations \cite{baconnier2022selective} or, in the case of free boundary conditions, flocking \cite{ferrante2013collective}. More recently, it has been shown how noise can induce oscillations \cite{baconnier2024noise}. In the limit of a rigid crystal, noise can either be treated on a mean-field basis \cite{musacchio2026flocking} or with the help of an adiabatic approximation \cite{hernandez2024model} both resulting in an effective Landau energy description with flocking as the result of spontaneous symmetry breaking. However, elastic deformations, crucial for the emergence of oscillations \cite{henkes2011active,baconnier2022selective} are not accounted for. 
A unified framework including both elasticity and noise, capable of quantitative predictions, is therefore still lacking.
%None of these approaches, furthermore, captures the dynamics in full and a unified framework including both elasticity and noise capable of quantitative predictions is lacking.

Here we develop a fully quantitative theory of self-aligning solids. It explains how collective oscillations emerge in disordered materials with noise, as is realistic for living systems. We first derive an exact nonlinear equation of the particle displacements in the solid and then linearize it using the normal modes, or phonons, of the material. 
%The resulting damped, driven oscillator equations then clearly explain how the observed global oscillations emerge as a function of alignment strength and noise, and match very well with particle-based simulations.
The resulting damped, driven oscillator equations explain how global oscillations emerge as a function of alignment and noise, and are an excellent match for particle-based simulations.
The framework applies equally to different forms of self-alignment and to free solids, explaining how flocking in periodic boundaries corresponds to oscillations in confinement. Furthermore, we fully solve the linearized dynamics at the continuum level to derive a general phase diagram of disordered self-aligning solids. We uncover the existence of traveling acto-elastic waves and show that the transition to sustained oscillations is a critical phase transition. 
A companion paper \cite{PRE} details the derivation of the linearized dynamics, and explores the phase diagram and the effect of nonlinearities. It also provides further predictions of experimental observables and a free-energy formulation for flocking solids.

\begin{figure}
\includegraphics[width=1\linewidth]{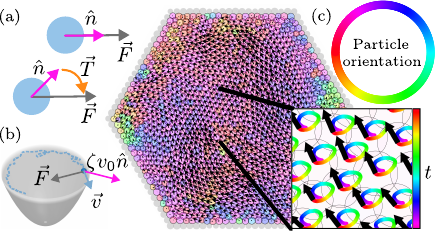}
\caption{(a) In self-alignment the torque $\vecnot{T}$ on a particle aligns its polarity $\hatnot{n}$ to the total force $\vecnot{F}$. (b) We linearize the dynamics around the state where elastic force $\vecnot{F}$ and self-propulsion force $\zeta v_0 \hatnot{n}$ balance, making the small resulting velocity tangential. (c) Collective oscillations in simulations with a pinned boundary, $J=0.1, \tau=100$. Black arrows indicate velocity vectors and disks are colored by the orientation of $\hatnot{n}$. Inset: particle trajectories over time (color).}
\label{fig:overview}
\end{figure}

\paragraph*{Microscopic model.} 
We consider a packing of $N$ particles in two dimensions - representing cells, people, or artificial agents - that evolve according to overdamped Langevin dynamics, with friction coefficient $\zeta$, including a polar active force $\vecnot{F}^{\text{act}}_i=\zeta v_0 \hatnot{n}_i$. In addition, we write rotational equations of motion for the angle $\theta_i$ of the unit polarity vector $\hatnot{n}_i = \cos (\theta_i) \hatnot{x} + \sin (\theta_i)\hatnot{y}$ that include alignment with the direction of the velocity $\hatnot{v}_i = \dot{\vecnot{r}}_i(t)/|\dot{\vecnot{r}}_i(t)|$,
\begin{equation}
    \zeta \dot{\vecnot{r}}_i\!=\!\! \sum_{j=1}^N \vecnot{F}_{ij} + \zeta v_0 \hatnot{n}_i, \quad \dot{\theta}_i \!= \!J (\hatnot{n}_i \times \hatnot{v}_i)\cdot \hatnot{z} + \sqrt{2 D_r}\eta_i,
    \label{eq:discrete_displacement_eom}
\end{equation}
where $J$ is the self-alignment strength and we include rotational noise $\langle \eta_i(t) \eta_j(t') \rangle = \delta_{ij}\delta(t-t')$ with persistence time $\tau=D_r^{-1}$ in the angular equation. This defines `unit' self-alignment \cite{szabo2006collective,henkes2011active}, in which particles experience a torque rotating their polarity vector to their velocity (or equivalently, force in the overdamped limit) direction as illustrated in Fig.~\ref{fig:overview}a.  To obtain the closely related `full' alignment with velocity, one replaces $\hatnot{v}_i$ in the coupling term with $\vecnot{v}_i$ which amounts to the substitution $J \rightarrow J v_i $ in Eq.~\eqref{eq:discrete_displacement_eom}; other modifications are also possible \cite{baconnier2025self}. 
For a solid deep in the jammed phase, a force-free reference state $\lbrace \vecnot{r}_{i,0}\rbrace$ exists, and we define the displacement vectors $\delta\vecnot{r}_i(t) \equiv \vecnot{r}_i(t) - \vecnot{r}_{i,0}$. This allows for linearization of the interactions as $\vecnot{F}_{ij} =  - \matnot{D_{ij}} \ \delta\vecnot{ r}_j(t)$, where $\matnot{D_{ij}}$ is the $2\times2$ submatrix of the dynamical matrix $\matnot{D}$, the 2nd order derivatives of the interaction potential \cite{kittel1976introduction,wyart2005effects}. This approach generalizes to multi-body interactions like the Vertex model \cite{henkesDenseActiveMatter2020,yan2019multicellular}.
The core difficulty here is that the angular dynamics is stochastic, while also containing strongly nonlinear alignment, as is clearly visible in the equation for $\hatnot{n}_i $ \cite{PRE},
\begin{equation}  
    \dot{\hatnot{n}}_i= J\left[\hatnot{n}_i\times\hatnot{v}_i\right]\times \hatnot{n}_i 
    - \frac{1}{\tau}\hatnot{n}_i+\sqrt{\frac{2}{\tau}}\eta_i \hatnot{z}\times\hatnot{n}_i,\label{eq:discrete_polarity_eom}
\end{equation}
which contains both a 3rd order term and multiplicative noise.
To pave the way for linearization, we eliminate the polarity vector $\hatnot{n}_i$ by taking the time derivative of Eq.~\eqref{eq:discrete_displacement_eom}~\cite{jung1987dynamical,
caprini2020spontaneous, capriniChiralActiveMatter2023,caprini2025odd,musacchio2026flocking}, and use the original equation Eq.~\eqref{eq:discrete_displacement_eom} again, see \cite{PRE} for full details. The result is an exact, but nonlinear equation which we return to in the continuum section [Eq.~\eqref{eq:nonlinear_displacement_continuum}]. 

%%%%%%%%%%%%%%%%%% Original big equation %%%%%%%%%%%%%%%%%
%The result is the following exact, nonlinear equation,
%\begin{align}
%\delta \ddot{\vecnot{r}}_i =& -\left[ \frac{\matnot{D_{ij}} }{\zeta} \!+\!\frac{\matnot{\delta_{ij}}}{\tau} +J \matnot{\delta_{ij}} \left(\frac{v_i}{v_0}\!-\!\frac{v_0}{v_i} \!+\!\frac{\matnot{D_{ik}} \ \delta \vecnot{r}_k}{\zeta v_i v_0} \!\cdot\!\delta \dot{\vecnot{r}}_i \right) \right] \delta \dot{\vecnot{r}}_j \nonumber\\
%&-\left[ \frac{1}{\tau} + J \left(\frac{v_i}{v_0} + \frac{\matnot{D_{ik}}\  \delta \vecnot{r}_k}{\zeta v_i v_0}  \cdot \delta \dot{\vecnot{r}}_i\right)\right] \frac{\matnot{D_{ij}}}{\zeta}   \delta \vecnot{r}_j  \nonumber \\
%&+ \sqrt{\frac{2}{\tau}} \eta_i \hatnot{z}\times \left(\delta \dot{\vecnot{r}}_i + \frac{\matnot{D_{ij}}}{\zeta} \delta \vecnot{r}_j\right),
%\label{eq:discrete_decoupled}
%\end{align}
%where $\matnot{\delta_{ij}}$ is the $2\times2$ identity. An equivalent equation for full alignment follows from substituting $J\rightarrow Jv_i$.

\paragraph*{Damped driven harmonic oscillator dynamics.}
In \cite{PRE} we fully detail the following linearization procedure: since $\matnot{D}$ is Hermitian in a jammed configuration, it has $2N$ eigenvalues $\{\lambda_{\nu}> 0 \} $, ordered by increasing value, and the corresponding eigenvectors $\{\vecnot{\chi}_{\nu}\}$ form a basis for the combined particle displacements $\delta\vecnot{R}$. Thus, $\delta\vecnot{R} = \sum_{\nu} a_{\nu}(t) \vecnot{\chi}_{\nu}$, where $a_{\nu}(t)$ is the time dependent amplitude of mode $\nu$.  Then, we note that in the disordered state preceding the onset of collective oscillations, particles are in almost-force-balance between the elastic and active forces, with a small nonzero velocity component tangent to the elastic well (Fig.~\ref{fig:overview}b) and we linearize around this state. Furthermore, approximating the noise projections by white noise and assuming a constant particle speed $v_i=v$, we obtain the linearized dynamics in terms of mode amplitudes $a_\nu$,
\begin{equation}
    \ddot{a}_{\nu}(t) = - \Gamma_{\nu} \dot{a}_{\nu}(t) - \Omega^2_{\nu} a_{\nu}(t) + v_0 \sqrt{\frac{2}{\tau}} w_{\nu}(t), \label{eq:oscillator}
\end{equation}
which represents harmonic oscillators with damping $\Gamma_{\nu}$ and natural frequency $\Omega_{\nu}$,
\begin{align} 
&\Gamma_{\nu} = \frac{\lambda_{\nu}}{\zeta}\!+\! \frac{1}{\tau} \!- \!\frac{J v_0}{2v} \!+\!\frac{J v}{2v_0}  
&\Omega_{\nu}^2 =\left(\!\frac{1}{\tau}\!+\!\frac{J v}{2v_0}\!\right)\!\frac{ \lambda_{\nu}}{\zeta}, \label{eq:omega_gamma_nu}
\end{align}
 driven by white noise $w_{\nu}(t)$ with mean 0 and variance $\langle w_{\nu}(t) w_{\rho}(t') \rangle = \frac{1}{2} \delta_{\nu, \rho}\delta(t-t')$. For full alignment, the equivalent equation substitutes $J \rightarrow Jv$ in Eqs.~\ref{eq:omega_gamma_nu}.
The nature of each mode is determined by the sign of $\phi_{\nu}=\Omega_{\nu}^2 - \Gamma_{\nu}^2/4$. For $\phi_{\nu}\leq 0$, damping dominates for mode $\nu$ (\emph{over}damped regime). For $\phi_{\nu}>0$, the mode is an \emph{under}damped oscillator, oscillating with frequency $\omega_{\nu} = \sqrt{\Omega_{\nu}^2 - \Gamma_{\nu}^2/4}$. Finally, the damping can vanish, with $\Gamma_{\nu}=0$, corresponding to \emph{un}damped, sustained, oscillations.
Classifying the nature of each mode requires knowledge of $v$. In the linearized theory, $v$ is the RMS velocity and therefore determined by the consistency equation $v^2=\frac{1}{N}\sum_{\nu} \langle|\dot{a}_{\nu}(t)|^2\rangle$. 
Although the equal time autocorrelation can be readily calculated as $\langle |\dot{a}_{\nu}(t) |^2 \rangle = \frac{v_0^2}{2 \tau\Gamma_{\nu}}$ \cite{PRE,chaikin2000principles,norrelykke2011harmonic}, we cannot analytically solve the consistency equation for a general, disordered packing without knowing its full mode spectrum. We therefore leave $v$ as a fit parameter when comparing to simulations (Fig. \ref{fig:phase_diagrams}a-b). 
%As we show below, in continuum the equivalent consistency equation can be solved and leads to the full phase diagram of the system (Fig. \ref{fig:phase_diagrams}c-d).
An important result is that the mode with the smallest eigenvalue $\lambda_{\nu}$ is always the least damped, and so the transition to sustained oscillations occurs first for the lowest mode. As in dense disordered solids these are typically extended \cite{van2010jamming}, they therefore correspond to the widely observed collective oscillations.
\begin{figure}
    \centering
    \includegraphics[width=1\linewidth]{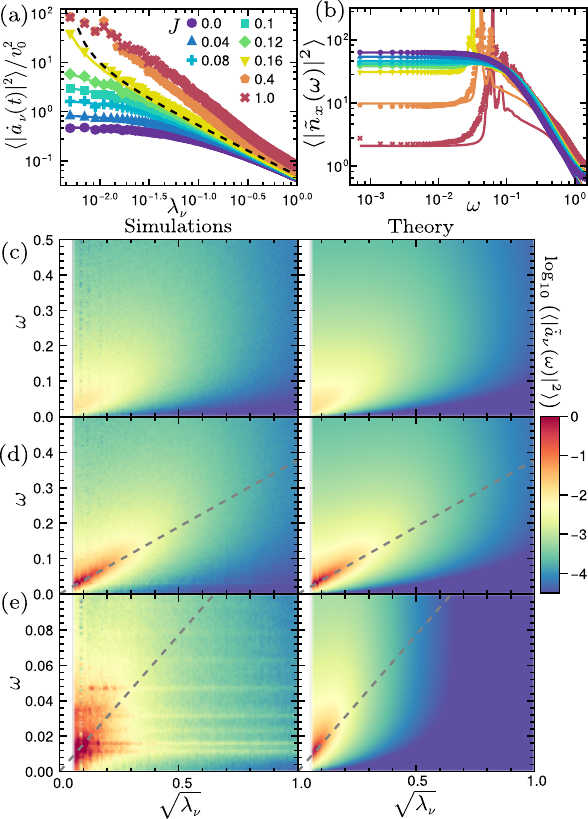}
    \caption{Steady state results for unit-alignment simulations with $\tau = 10$ compared to theory. (a) Velocity projections. (b) Polarity spectrum (log-log scale). (c) Mode spectra of simulations (left column) and theory (right column), $J=0.04$. (d) Mode spectra of simulations and theory, $J=0.16$. (e) Mode spectra in the nonlinear regime at $J=0.04$ for much smaller angular noise $D_r=0.01$.}
    \label{fig:ua_Dr_0p1_results}
\end{figure}
\begin{figure}
    \centering
    \includegraphics[width=1\linewidth]{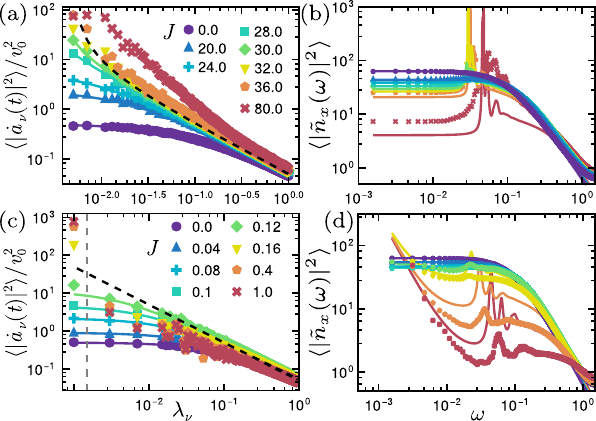}
    %\caption{(a) Full alignment velocity projections for different values of $J$, (b) polarity spectrum  at $D_r=0.1$, and (c) mode spectrum for $J=28$, all at $D_r=0.1$. (d) Velocity projections for unit alignment with periodic boundary conditions, (e) the corresponding polarity spectrum, all at $D_r=0.1$. (f) Mode spectrum for pinned unit alignment system, $J=0.04$ for much smaller angular noise $D_r=0.01$. \sander{This figure will be updated., zero point removed}}
    \caption{(a) Full alignment velocity projections for different values of $J$ and (b) polarity spectrum  at $D_r=0.1$. (c) Velocity projections for unit alignment with periodic boundary conditions, (d) the corresponding polarity spectrum, all at $D_r=0.1$. }
    %(f) Mode spectrum for pinned unit alignment system, $J=0.04$ for much smaller angular noise $D_r=0.01$. \sander{This figure will be updated., zero point removed}}
    \label{fig:fa_alignment_flocking_low_noise}
\end{figure}
\paragraph*{Comparison to simulations.}
We simulate a dense packing of active self-aligning particles in hexagonal confinement (made of pinned particles), see Fig.\ref{fig:overview}c. Interior particles evolve according to Eq.~\eqref{eq:discrete_displacement_eom} with interparticle forces deriving from a one-sided harmonic spring potential. We work at high density (packing fraction $\phi=1.3$), where the packing due to 0.3 polydispersity in radii assumes a disordered jammed configuration. We then switch on small activity ($v_0=0.01$) and self-alignment, with the packing remaining solid at all times. As a last step, we relax the final configuration to the potential minimum.
We then extract the normal modes and  project the steady state dynamics to compare it to the analytical result for nonzero damping $\Gamma_{\nu}$, as shown in Fig.~\ref{fig:ua_Dr_0p1_results}a for increasing aligning strength $J$. After fitting $v$ to match the first mode only (orange hexagons and pink plusses in Fig.~\ref{fig:phase_diagrams}), theory (lines) matches simulations (scatters) very well up to the value of $J\approx 0.16$ (yellow) that corresponds to the critical line $\Gamma_{1}=0$: for increasing $J$, the dynamics of the solid increasingly concentrates on the lowest modes. We monitor the emergence of oscillations by calculating the temporal spectrum of $n_x$, both in simulations and the linearized theory where \cite{PRE},
\begin{equation}
    \langle \tilde{{n}}_x(\omega) \tilde{n}_x(\omega') \rangle=\sum_{\nu=1}^{2N}\left[1 + \frac{ \lambda_{\nu}^2}{\zeta^2\omega^2}\right]\frac{ \langle {\tilde{\dot{a}}}_{\nu}(\omega) \tilde{\dot{a}}_{\nu}(\omega') \rangle}{2N v_0^2},
\label{eq:discrete_polarity_spectrum}
\end{equation}
which includes the velocity mode spectrum 
\begin{align}
    \langle \tilde{\dot{a}}_{\nu}(\omega)  \tilde{\dot{a}}_{\nu}(\omega') \rangle= \frac{v_0^2 \frac{1}{\tau} 2 \pi \delta(\omega+\omega') \omega^2}{ \left(\Omega_{\nu}^2 - \omega^2 \right)^2+ \omega^2 \Gamma_{\nu}^2}.
    \label{eq:discrete_mode_velocity_spectrum}
\end{align}

For small $J<0.08$, we observe that the polarity spectrum shows no peaks (Fig.~\ref{fig:ua_Dr_0p1_results}b) and furthermore that the mode spectrum (Fig.~\ref{fig:ua_Dr_0p1_results}c) shows a diffusive spectrum dominated by the damping term $\Gamma_{\nu}^2 \omega^2$.
Then, around $J=0.08$, the first modes become underdamped oscillators with $\phi_{\nu}>0$, as evidenced by the emergence of a peak at nonzero frequency $\omega$ in the polarity spectrum (Fig.~\ref{fig:ua_Dr_0p1_results}b and Fig. 3c in \cite{PRE}). Increasing $J$ further, the damping keeps decreasing until it reaches $\Gamma_1=0$ around $J=0.16$ and we see a strong condensation on the low modes. In addition,  the oscillation frequency of each mode approximates $\omega_{\nu} \approx \sqrt{\lambda_{\nu}/\zeta}\sqrt{1/\tau + Jv/(2v_0)} $ (dashed line in Fig.~\ref{fig:ua_Dr_0p1_results}d) for the low modes, indicating very small damping and a linear dispersion relation that, as we show below, corresponds to the system supporting travelling waves. 
%Moreover, the continuum formulation discussed below will show that the transition to undamped oscillations is a critical phase transition.

For even larger $J>0.16$, the linear theory breaks down since it predicts negative damping.
%and thus in this regime nonlinearities dominate the dynamics. 
In this region of nonlinear undamped oscillations, we observe velocity projections that clearly lie above the critical line (dashed in Fig.~\ref{fig:ua_Dr_0p1_results}a). Still, determining $v$ from the assumption that $\Gamma_1=0$ in this regime does reproduce the polarization spectra well (Fig.~\ref{fig:ua_Dr_0p1_results}b and green pentagons in Fig.~\ref{fig:phase_diagrams}a). We infer that the nonlinearities act to keep the damping of the lowest mode nonnegative, and that they manifest as the driving of higher modes by low modes, which is clearly visible at lower noise (Fig.~\ref{fig:ua_Dr_0p1_results}e).

\paragraph*{Full alignment and flocking.} We now briefly demonstrate the generality of the theoretical framework. For full alignment, the self-aligning torque depends on the full velocity vector instead of only its direction. At the linear level, this simply leads to a substitution $J\rightarrow Jv$ in Eqs.~\ref{eq:omega_gamma_nu}. Indeed, as shown in Fig.\ref{fig:fa_alignment_flocking_low_noise} a-b, the match between theory and simulations is also excellent in this case. 
Returning to unit alignment, we now consider a solid with periodic boundary conditions (PBC), so that the two lowest modes correspond to uniform translations with $\lambda_1 = \lambda_2 = 0$. Since the PBC preclude a rotational eigenmode, the elastic modes remain orthogonal even for finite displacements \cite{hernandez2024model,melio2024soft}. In consequence, all the previous steps carry over, yielding the velocity projections and polarity spectra shown in Fig.~\ref{fig:fa_alignment_flocking_low_noise}c-d. As $J$ is increased, the polarity spectrum Fig.~\ref{fig:fa_alignment_flocking_low_noise}d starts to show a peak at zero frequency, corresponding to flocking of the solid \cite{giavazzi2018flocking,malinverno2017endocytic,paoluzzi2024flocking}. Strikingly, we also observe a secondary peak at nonzero frequency, signaling oscillations even in the flocking state. Going into the nonlinear regime, we note that in contrast to the confined solid, the amplitude of higher modes is reduced in favor of the condensation onto the two translations. 

\paragraph{Continuum theory.}
The discrete theory so far assumes knowledge of the dynamical matrix, which is challenging to measure even in thermal equilibrium \cite{chen2010low,ghosh2010density,henkes2012extracting}. For a more general description of self-aligning solids, we therefore turn to a continuum formulation where we approximate the solid as an elastic sheet with bulk modulus $B$ and shear modulus $\mu$, and write the equivalent active elastic continuum equations for the displacement field $\vecnot{u}(\vecnot{r},t)$,
%\begin{equation}
    $\zeta\dot{\vecnot{u}}=  B  \nabla\left( \nabla \cdot \vecnot{u}\right) +  \mu \nabla^2 \vecnot{u} + \zeta v_0 \hatnot{n}$,
    %\label{eq:co_displacement_eom}
%\end{equation}
%in which we defined $v\equiv | \dot{\vecnot{u}}|$, and 
where $\zeta$ is a scalar friction density. 
The polarity field $\hatnot{n}(\vecnot{r},t)$ follows Eq.~\eqref{eq:discrete_polarity_eom}, but is now promoted to a field $\hatnot{n}_i \rightarrow \hatnot{n}(\vecnot{r},t)$. 
Likewise, the rotational noise field $\eta(\vecnot{r},t)$ has zero mean and variance $\langle \eta(\vecnot{r},t) \eta(\vecnot{r}',t')\rangle=b^2 \delta(\vecnot{r}-\vecnot{r}')\delta(t-t')$, with $b$ the coarse-graining length scale. As before, substituting $J\rightarrow Jv$ recovers full alignment. 
%Without self-alignment, this continuum model represents ABP solids and predicts mesoscopic space-time correlations~\cite{henkesDenseActiveMatter2020}. 
Employing the same decoupling steps as in the discrete theory \cite{PRE}, we obtain an exact equation for the displacement field $\vecnot{u}(\vecnot{r},t)$ 
\begin{align}
    \ddot{\vecnot{u}} = & -\frac{1}{\zeta}\matnot{D}(\dot{\vecnot{u}})-\left[\frac{1}{\tau}+J\left( \frac{v}{v_0} - \frac{v_0}{v}+\frac{\matnot{D}(\vecnot{u})}{\zeta v v_0}\cdot \dot{\vecnot{u}}\right) \right]\dot{\vecnot{u}} \nonumber \\
    &-\left[ \frac{1}{\tau} + J\left(\frac{v}{v_0} +\frac{\matnot{D}(\vecnot{u})}{\zeta v v_0}\cdot \dot{\vecnot{u}}\right)\right]\frac{1}{\zeta}\matnot{D}(\vecnot{u}) \nonumber \\
    &+\sqrt{\frac{2}{\tau}}\eta(\vecnot{r},t)\hatnot{z}\times \left[\dot{\vecnot{u}}+ \frac{1}{\zeta} \matnot{D}(\vecnot{u}) \right],
\label{eq:nonlinear_displacement_continuum}
\end{align}
where we define $\matnot{D}(\vecnot{u})= -B \nabla\left(\nabla \cdot \vecnot{u}\right) - \mu \nabla^2 \vecnot{u}$, the differential operator equivalent to the dynamical matrix in the discrete treatment.
%essentially the same equation as Eq.~\ref{eq:discrete_decoupled}, but with the mapping $\matnot{D_{ij}}\delta \vecnot{r}_i \rightarrow \matnot{D}(\vecnot{u})= -B \nabla\left(\nabla \cdot \vecnot{u}\right) - \mu \nabla^2 \vecnot{u}$, the differential operator equivalent to the dynamical matrix in the discrete treatment.

The linearization around elastic and active force balance then again yields the linearized dynamics, which can now be solved by going to spatiotemporal Fourier space $\vecnot{u}(\vecnot{r},t)\rightarrow \vecnot{U}(\vecnot{q},\omega)$ and decomposing $\vecnot{U}(\vecnot{q},\omega)$ in terms of longitudinal and transverse components, the plane wave eigenmodes of $\matnot{D}$ (see \cite{PRE} for details).  
%$U_{\parallel}(\vecnot{q},\omega) \equiv \vecnot{U}(\vecnot{q},\omega) \cdot \hatnot{q}$, and the transversal component $U_{\perp}(\vecnot{q},\omega) \equiv \vecnot{U}(\vecnot{q},\omega)-U_{\parallel}(\vecnot{q},\omega)\hatnot{q}$, see \cite{PRE} for details. 
We obtain the following dispersion relation of self-aligning active solids:
\begin{align}
    \omega_{\perp}^2 =& -i\omega\Gamma_{\perp}(q) + \Omega^2_{\perp}(q) \label{eq:dispersion_relation} \\
    =&-i\omega \left(\frac{\mu}{\zeta} q^2 + \frac{1}{\tau} - \frac{Jv_0 }{2v} + \frac{Jv}{2v_0} \right) + \left( \frac{1}{\tau}+ \frac{Jv}{2v_0}  \right)\frac{\mu}{\zeta} q^2 \nonumber,
\end{align}
for transverse waves and similarly for longitudinal ones (replace $\mu\rightarrow \mu + B$). Eq.~\eqref{eq:dispersion_relation} is the classic expression for damped, elastic travelling sound waves \cite{chaikin2000principles}, but now with an active origin: 
These acto-elastic waves are driven by the particle motility interacting with the elasticity of the solid and carry an explicit dependence on alignment and noise strength.
%not only is the excitation of these waves the result of the motility at the particle level but even more remarkable is that the effective medium parameters that this wave travels through depends on the activity $v_0$, persistence time $\tau$ and the alignment strength $J$, 
%which is why we coin these waves "acto-elastic" travelling waves. 
Importantly, longitudinal or transverse traveling waves only exist when $\phi_{\perp}(q)\equiv \Omega^2_{\perp}(q) -\Gamma^2_{\perp}(q)/4>0$, and equivalent for $\parallel$, just as in the discrete case. The damping can also reach zero, heralding the transition to the globally oscillating state. This happens first for the transverse shear waves, and at the smallest $q$, that is $\Gamma_{\perp}(q_{\mathrm{min}})=0$, which for a system of size $L$ is $q_{\mathrm{min}} =q_{L} \equiv \frac{2 \pi}{L}$. Their undamped wave speed is then given by
$c=\sqrt{\left[\frac{1}{\tau} + \frac{Jv}{2v_0}\right]\frac{\mu}{\zeta}}$. 

\begin{figure}
\includegraphics[width=1\columnwidth]{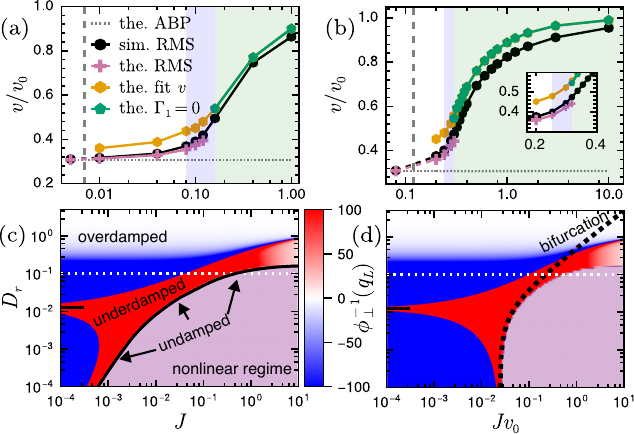}
\caption{Top row: Root mean square (RMS) velocity as a function of alignment $J$ for $D_r=0.1$ and (a) unit alignment (b) full alignment. Shown are the empirical RMS velocity from simulations (black dots), 
the $v$ obtained from matching the projection of the lowest mode (orange hexagons), the $v$ resulting from summing mode amplitudes (pink plusses) and finally the $v$ where $\Gamma_{1}=0$ (green pentagons). Blue and green shades correspond to the underdamped and undamped nonlinear regime, and the horizontal dashed line is $v$ from the exact Active Brownian Particle (ABP) theory at $J=0$. Bottom row: Continuum theory phase diagram for unit alignment (c) and full alignment (d), highlighting the overdamped, underdamped and freely oscillating regimes, for parameters matching the simulations, system size $L=40$ and $\mu=0.5$, $B=1$, $v_0=0.01$, $\zeta=1$. $D_r=0.1$ is shown as a white dotted line.} 
 \label{fig:phase_diagrams}
\end{figure}
\paragraph{Phase diagram of self-aligning solids.}
From the linearized theory, we obtain the transverse (and similarly the longitudinal) velocity spectrum, 
$\langle |\tilde{v}_{\perp}(\vecnot{q},t)|^2 \rangle = \frac{(2\pi)^2 \frac{v_0^2}{\tau} b^2  }{2\Gamma_{\perp}(q)}$. 
%\begin{equation}
%    \langle |\tilde{v}_{\perp}(\vecnot{q},t)|^2 \rangle = \frac{(2\pi)^2 \frac{v_0^2}{\tau} b^2  }{2\Gamma_{\perp}(q)} 
%    =\frac{2\pi^2 \frac{v_0^2}{\tau} b^2  }{\frac{1}{\tau}-  \frac{Jv_0}{2v} + \frac{Jv}{2v_0}+ \frac{\mu}{\zeta} q^2 }.\label{eq:velocity_spectrum_continuum}
%\end{equation}
Now, as detailed in \cite{PRE}, we can integrate this back to real space to obtain an explicitly system-size cutoff dependent $\langle |v_{\perp}(v) |^2 \rangle (L)$, and use it with the consistency equation for the kinetic energy of the system, $v^2(L) = \langle |v_{\perp}(v) |^2 \rangle (L) + \langle |v_{\parallel}(v) |^2 \rangle (L)$.
Solving this equation numerically yields $v(L)$ and thus the phase diagrams in Fig.~\ref{fig:phase_diagrams}c-d, shown for a system size $L=40$ corresponding to the simulations, for unit and full alignment (left and right). For reference, we plot the RMS velocity $v$ of the simulations and several approximations in Fig.~\ref{fig:phase_diagrams}a-b, showing that $v$ can be interpreted as an order parameter signaling the transition to oscillations.
%\paragraph{Critical transition to sustained oscillations}
We obtain a classic \cite{saarloos2024soft} velocity correlation function of the type  $\langle |v(q)|^2 \rangle \sim \frac{1}{1+(\xi q)^2}$, with a correlation length $\xi$ given by 
\begin{equation}\xi = \sqrt{\frac{\mu}{\zeta}}\left[\frac{1}{\tau}-\frac{Jv_0}{2v} + \frac{Jv}{2v_0}\right]^{-1/2},\end{equation}
and as usual with $J\rightarrow Jv$ for full alignment.
In the limit where $L\rightarrow\infty$, this correlation length diverges as the lowest transverse mode becomes undamped. Hence we conclude that the transition to the sustained, undamped, oscillations is a critical phase transition.  

There is furthermore a notable difference between unit and full alignment. The damping of the lowest mode for full alignment is given by  $\Gamma_{\perp}(q_L)=\frac{1}{\tau} - \frac{J v_0}{2} + \frac{J v^2}{2v_0} + \frac{\mu}{\zeta}q_L^2$. At the transition when $\Gamma_{\perp}(q_L)=0$, we invert this and for the resulting $v$ to be nonzero and hence for undamped oscillations to be possible, this requires $Jv_0> 2\left(D_r+\mu q_L^2/\zeta \right)$. Ref.~\cite{baconnier2024noise} predicts this precise condition as a Hopf bifurcation between disordered motion and the noise-induced collective actuation regime (undamped global oscillations). From Figs.~\ref{fig:phase_diagrams}d, we see that for small $D_r$ the transition to undamped oscillations is indeed well described by this bifurcation line. However, at larger noise, the transition diverges from this line, and furthermore, the above does not predict a transition at all in the unit-alignment case, contrary to observations and our theory.

\paragraph*{Discussion.} In this work, we have derived a general theory of disordered self-aligning solids and solved the linearized dynamics at the continuum level. Having done so, the idea that self-alignment leads to global oscillations in disordered solids is now on firm theoretical ground. Given the pervasiveness of this minimal coupling between motility and elasticity, self-aligning solids are ubiquitous \cite{baconnier2025collective}, and our phase diagram allows for a simple classification. For example, epithelial cell layers either show \cite{peyretSustainedOscillationsEpithelial2019,petrolli2019confinement} or do not show \cite{kammeraat2025correlated} oscillations and are likely near the transition border at moderate noise. The striking crowd oscillations reported in \cite{helbing2007dynamics,gu2025emergence} may be in a similar regime. In contrast, lab-based collective actuation \cite{baconnier2022selective,baconnier2023discontinuous} is consistent with the low-noise, high alignment nonlinear regime. 
Our results may also help to develop strategies to either initiate or prevent such oscillations and waves, e.g. pressure waves in human crowds.
%Going beyond classification, the current work should prove fruitful in  \emph{initiating} or \emph{preventing} (\textit{e.g.} in the case of pressure waves in human crowds) these oscillations and accompanying waves in biological and artificial materials. 

\begin{acknowledgments}
\paragraph{Acknowledgments.} We thank Y.-E. Keta for helpful early discussions. Furthermore, we also thank P. Baconnier and O. Dauchot for interesting discussions. We thank  A. Hernandez and L. Puggioni for insightful discussions about the continuum theory. This work was performed using the compute resources from the Academic Leiden Interdisciplinary Cluster Environment (ALICE) provided by Leiden University.
\end{acknowledgments}

%For now, separate the appendix onto a separate page
\appendix

\bibliography{references} % Produces the bibliography via BibTeX.

\begin{thebibliography}{44}
\bibitem [{PRE()}]{PRE}%
  \BibitemOpen
  \href@noop {} {}\bibinfo {howpublished} {See companion paper at [URL will be
  inserted by publisher]}\BibitemShut {NoStop}%
\end{thebibliography}
 
\end{document}